\documentclass{article}
\usepackage{arxiv}
\usepackage[utf8]{inputenc}
\usepackage[T1]{fontenc}
\usepackage{xcolor}
\usepackage[sort&compress, round]{natbib}
\definecolor{blendedblue}{rgb}{0.2, 0.2, 0.6}
\usepackage{graphicx}
\usepackage[bookmarks   = true,
            citecolor   = blendedblue,
            colorlinks  = true,
            linkcolor   = blendedblue,
            urlcolor    = blendedblue,
            linktocpage = false,
            hyperindex  = true]{hyperref}
\usepackage{booktabs}
\usepackage{amsfonts}
\usepackage{amsmath, amssymb, amsthm}
\usepackage{url}
\usepackage{doi}
\usepackage{lmodern}
\usepackage{orcidlink}

\usepackage[labelsep=period]{caption}

\renewcommand{\headeright}{}
\renewcommand{\undertitle}{}

\usepackage{parskip}
\makeatletter
\renewcommand\@biblabel[1]{#1.}
\makeatother

\title{The $np$-Chart with 3-$\sigma$ Limits and the ARL-Unbiased $np$-Chart Revisited}
\renewcommand{\shorttitle}{The $np$-Chart with 3-$\sigma$ Limits and the ARL-Unbiased $np$-Chart Revisited}
\date{}

\newcommand{\publisherbanner}{%
  \fbox{%
    \parbox[b]{\dimexpr\textwidth-2\fboxsep-2\fboxrule\relax}{%
      \centering\linespread{1}\footnotesize
      This is an Accepted Manuscript of an article published by De Gruyter in \emph{Stochastics and Quality Control} on 27~October~2022, available at \url{https://doi.org/10.1515/eqc-2022-0032}.\\[2pt]
      Please cite the published version: Morais,~M.~C., Wittenberg,~P. and Cruz,~C.~J. (2022). The $np$-chart with 3-$\sigma$ limits and the ARL-unbiased $np$-chart revisited. \emph{Stochastics and Quality Control}, 37(2):107--116.}}}
\fancypagestyle{firstpage}{%
  \fancyhf{}%
  \cfoot{\raisebox{-6pt}[0pt][0pt]{\publisherbanner}}}

\author{Manuel Cabral Morais\orcidlink{0000-0002-2214-2910}\\
	Dept. of Mathematics \& CEMAT\\
	Instituto Superior T\'ecnico\\
	Universidade de Lisboa, Portugal\\
	\texttt{maj@math.ist.utl.pt} \\
	\And
	Philipp Wittenberg\orcidlink{0000-0001-7151-8243}\\
	Dept. of Mathematics and Statistics\\
	Helmut Schmidt University\\
	Hamburg, Germany\\
	\texttt{pwitten@hsu-hh.de} \\
	\And
	Camila Jeppesen Cruz\\
	Instituto Superior T\'ecnico\\
	Universidade de Lisboa, Portugal\\
	\texttt{camilajeppecruz@gmail.com} \\
}

\begin{document}
\maketitle
\thispagestyle{firstpage}

\begin{abstract}
In the statistical process control literature, counts of nonconforming items are frequently assumed to be independent and have a binomial distribution with parameters $(n, p)$, where $n$ and $p$ represent the fixed sample size and the fraction nonconforming.
In this paper, the traditional $np$-chart with 3-sigma control limits is reexamined.
We show that, even if its lower control limit is positive and we are dealing with a small target value $p_0$ of the fraction nonconforming $(p)$, this chart average run length (ARL) function achieves a maximum to the left of $p_0$.
Moreover, the in-control ARL of this popular chart is also shown to vary considerably with the fixed sample size $n$.
We also look closely at the ARL function of the ARL-unbiased $np$-chart proposed by
\citet{Morais2016}, which attains a pre-specified maximum value in the in-control situation.
This chart triggers a signal at sample $t$ with probability one, if the observed number of nonconforming items, $x_t$, is beyond the lower and upper control limits ($L$ and $U$);
probability $\gamma_L$ (resp.\ $\gamma_U$), if $x_t$ coincides with $L$ (resp.\ $U$).
A graphical display for the ARL-unbiased $np$-chart is proposed, taking advantage of the {\it qcc} package for the R statistical software.
Furthermore, as far as we have investigated, its control limits can be obtained using three different search algorithms;
their computation times are thoroughly compared.
\end{abstract}
\bigskip
\noindent
{\it Keywords:} Average Run Length, Randomization Probabilities, Statistical Process Control

\noindent
{\it MSC:} 62P30
\vfill


\section{A closer look at the np-chart with 3-\texorpdfstring{$\sigma$}{sigma} control limits}

The building block of the control statistics of the charts for the fraction nonconforming $(p)$ is the total number of nonconforming items in the $t$-th sample of size $n$, $X_t$.

When we assume that $ \{ X_t: t \in \mathbb{N} \}$ is a sequence of independent and identically distributed (i.i.d.) to a random variable (r.v.) $X \sim \mbox{binomial}(n, p)$, the traditional $np$-chart with 3-sigma limits is by far the most popular statistical process control (SPC) tool when it comes to the detection of shifts from a target fraction of nonconforming units $p_0$ to $p=p_0+\delta$, where $\delta \in (-p_0,1-p_0) \backslash \{0\}$.

As pointed out by
\cite{Morais2016},
this chart triggers an alarm at sample $t$ if the control statistic is beyond the lower and upper control limits ($LCL$ and $UCL$), defined as the following ceiling and floor functions of $n$ and $p_0$:
\begin{align}
LCL & =  \left\lceil \, \max\left\{ 0, \, np_0 - 3 \sqrt{np_0(1-p_0)} \right\} \, \right\rceil
\label{eq-LCLnpchartwith3sigmacontrollimits} \\
UCL & =  \left\lfloor \, np_0 + 3 \sqrt{np_0(1-p_0)} \, \right\rfloor.
\label{eq-UCLnpchartwith3sigmacontrollimits}
\end{align}
The performance of this chart for the fraction nonconforming is usually assessed in terms of the number of samples taken until a signal is triggered, the run length (RL), given the fraction nonconforming, $RL(p)$.
Since the control statistics are i.i.d.\
$RL(p) \sim \mbox{geometric}(\xi(p))$, where
\begin{align}
\xi(p)
& = P(\mbox{signal} \mid p)
= 1-\sum_{x=LCL}^{UCL} P_{n,p}(x),
\end{align}
with $P_{n,p}(x) = {n \choose x} p^x (1-p)^{n-x}$
for $x = 0, 1, \dots, n$. 
The associated average run length (ARL) function is given by
\begin{equation}
ARL(p) = 1/\xi(p).
\end{equation}

Regrettably, $np$-charts with 3-$\sigma$ limits are inadequate in detecting decreases in $p_0$.
If $p_0 \leq 9/(n+9)$
(i.e., $n \leq 9 (1-p_0)/p_0$), 
then $LCL=0$, resulting in an upper one-sided $np$-chart.
As a consequence, it would take this chart longer, on average, to detect any reduction in the fraction nonconforming than to trigger a false alarm, as put by \cite{Morais2016}. 

This author also reminds us that selecting a sample size $n$ in order to get a positive LCL requires a sample size verifying $n > 9(1-p_0)/p_0$.
However, taking $n$ larger than or equal to $n_{min} = \lfloor 9(1-p_0)/p_0 \rfloor+1$, as suggested by \citet[p.\ 182]{Ryan1989} and \citet[p.\ 184]{Ryan2011},
can lead to {\it impractical sample sizes}, namely for small values of $p_0$.
Indeed, for $p_0=0.005$, we get $n_{\min}=1791+1$ 
(see \citealp[p.\ 192, Table 6.4]{Ryan2011}).

However,
\cite{Morais2016}
failed to add that, for $LCL>0$ (i.e., $n > 9 (1-p_0)/p_0$), the ARL function of an $np$-chart with 3-$\sigma$ control limits takes its maximum value at
\begin{align}
\delta^\star (p_0)
& = \mbox{argmax}_{\delta \in (-p_0,1-p_0)} \, ARL(p_0 + \delta) \nonumber\\
& =  \frac{\left[\frac{B(UCL+1, n-UCL)}{B(LCL, n-LCL+1)}\right]^{\frac{1}{UCL-LCL+1}}}{1+\left[\frac{B(UCL+1, n-UCL)}{B(LCL, n-LCL+1)}\right]^{\frac{1}{UCL-LCL+1}}}-p_0,
\label{argmax}
\end{align}
where the beta function is defined as $B(x,y) = \int_0^1 z^{x-1} (1-z)^{y-1} \, dz$, for $x,y > 0$.
The proof of this result can be found in
\citet[pp.\ 6--7]{Cruz2019}.

\begin{figure}[!htb]
\centering
\scalebox{0.55}{\includegraphics{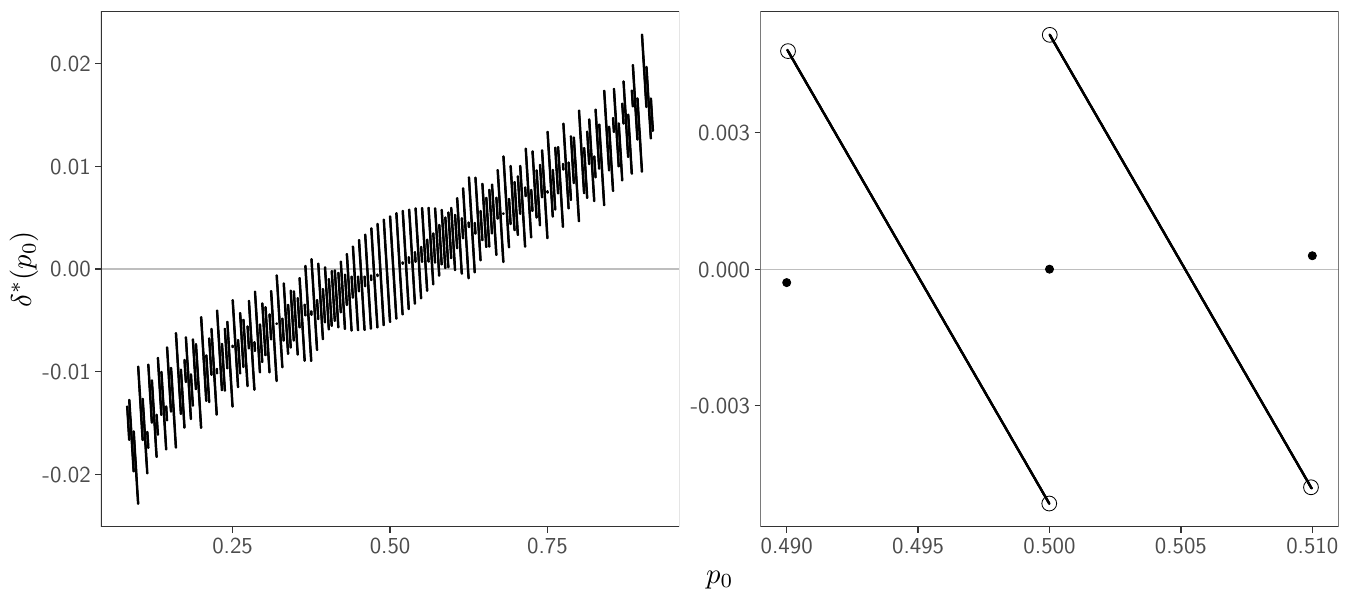}}
\caption{Plots of $\delta^\star(p_0)$, for the $np$-chart with 3-$\sigma$ limits and $n= 100$.}
\label{MCMPWCJC_Figure1_argmax}
\end{figure}

Figure \ref{MCMPWCJC_Figure1_argmax} depicts the behaviour of $\delta^\star (p_0)$ for $n=100$ and a target value of the fraction nonconforming $p_0$ in the intervals $(9/(n+9),1-9/(n+9)) \simeq (0.082569, 0.917431)$ and $[0.49,0.51]$.
This figure leads us to conclude that, for customarily small values of $p_0$, the maximum of the ARL function of the $np$-chart with 3-$\sigma$ control limits is achieved at $p=p_0+\delta^\star(p_0)$ to the left of $p_0$.
Consequently, this chart takes longer, on average, to detect some decreases in $p_0$ than to trigger a false alarm, even when $LCL > 0$. Figure \ref{MCMPWCJC_Figure1_argmax} also shows that $\delta^\star (p_0)$ has a root at an absurdly large value of the target fraction nonconforming $p_0=0.5$ or at several other values of $p_0$ close to $0.5$, such as $p_0 \simeq 0.494842, 0.505158$.
It is also apparent from Figure \ref{MCMPWCJC_Figure1_argmax}
that $\delta^\star (p_0)$ is very close to 0 for various values of $p_0$ around $0.5$.
When $n=100$, the smallest and largest roots of $\delta^\star (p_0)$ are $p_0 = 0.386565$, $0.613435$; these two values have also been rounded to six decimal places.

\begin{figure}[!htb]
\centering
\scalebox{0.55}{\includegraphics{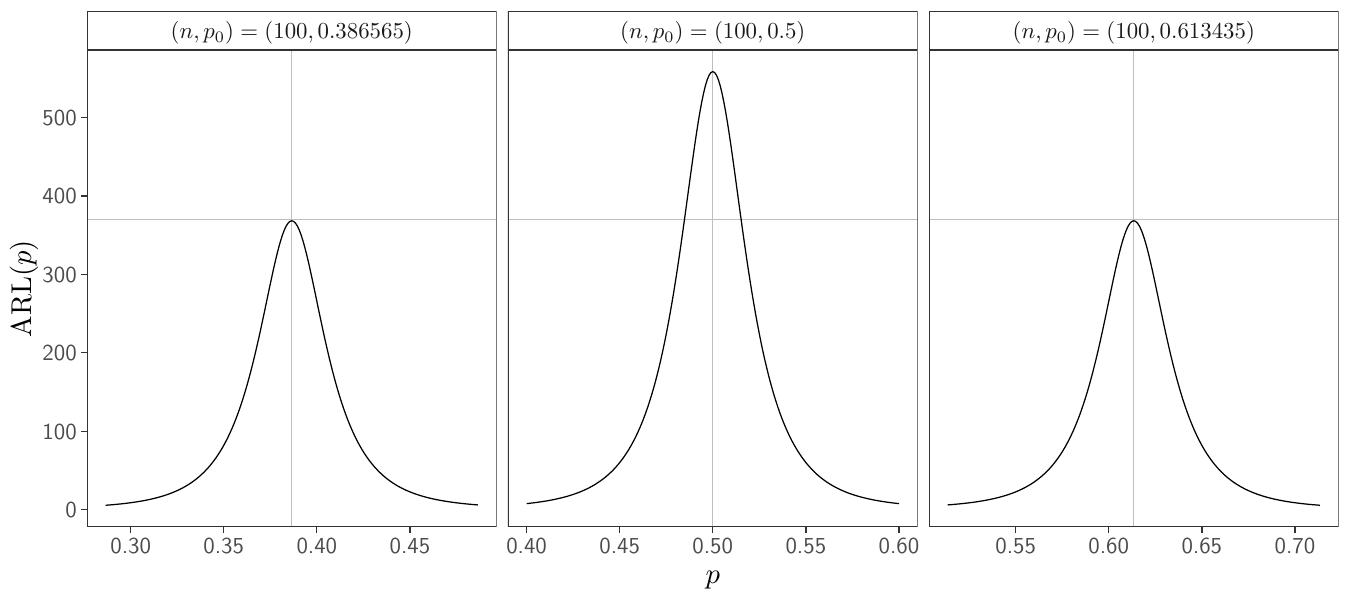}}
\caption{ARL profiles of $np$-charts with 3-$\sigma$ control limits.}
\label{MCMPWCJC_Figure2_ARLunbiasedNPcharts}
\end{figure}
\begin{figure}[!htb]
\centering
\scalebox{0.55}{\includegraphics{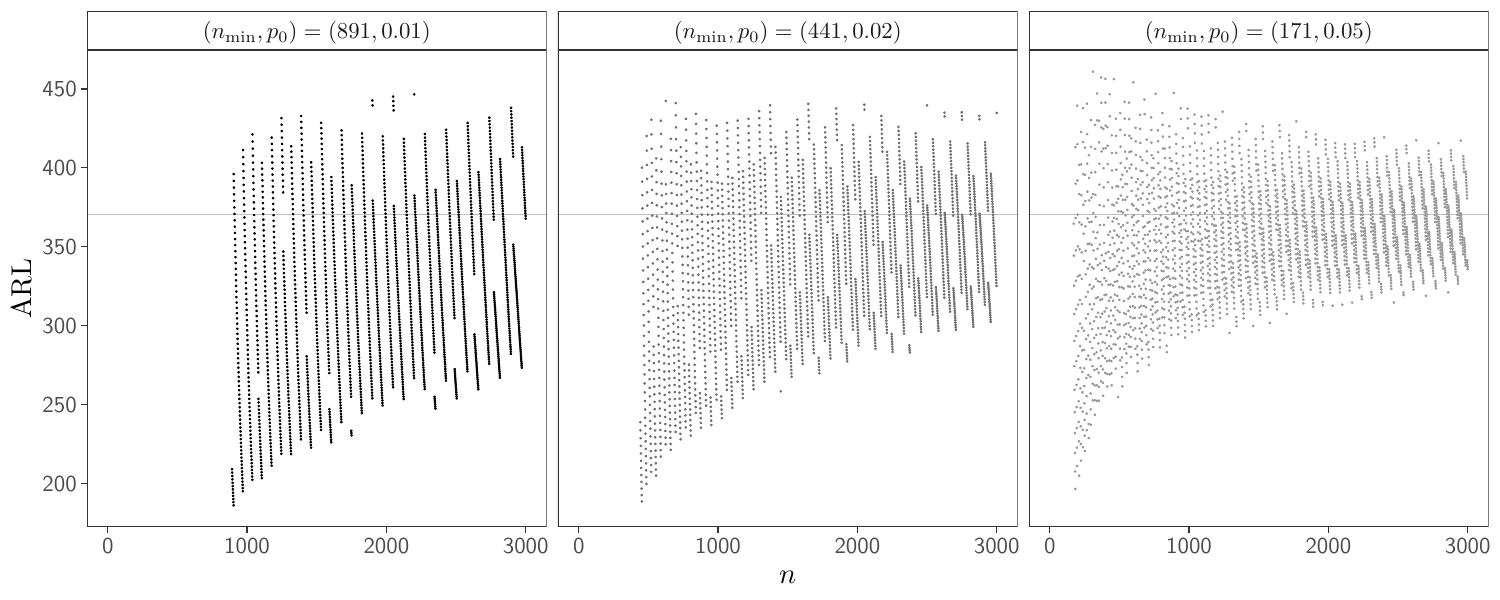}}%
\caption{In-control ARL of $np$-charts with 3-$\sigma$ control limits and
$n= \left\lceil 9(1-p_0)/p_0 \right\rceil +1, \dots, 3000$.}
\label{MCMPWCJC_Figure3_InControlARLvaryingsamplesize}
\end{figure}

The plots in Figure \ref{MCMPWCJC_Figure2_ARLunbiasedNPcharts}
refer to $n=100$ and $p_0 = 0.386565, 0.5, 0.613435$.
Unsurprisingly, all the ARL profiles in Figure \ref{MCMPWCJC_Figure2_ARLunbiasedNPcharts}
are unbiased because all out-of-control ARL values are smaller than the in-control ARL.
Interestingly, none of the in-control ARL values coincides with the one of a $\bar{X}$-chart for the process mean of normal output, $[1-\Phi(3)+\Phi(-3)]^{-1} \simeq 370.4$.
In fact, we can affirm that, for $n=100$:
$(p_0, ARL(p_0))= (0.386565, 368.447)$, $(0.5, 558.681), \, (0.613435, 368.447)$;
$p_0=0.5$ leads to an in-control ARL that differs substantially from 370.4, even though the normal approximation to the $\mbox{binomial}$ $(100,0.5)$ distribution is fairly good.
Furthermore, the in-control ARL of the associated $np$-chart with 3-$\sigma$ control limits varies wildly with the sample size $(n= \left\lceil 9(1-p_0)/p_0 \right\rceil +1, \dots, 3000)$, as
illustrated by
Figure \ref{MCMPWCJC_Figure3_InControlARLvaryingsamplesize},
for $p_0= 0.01, 0.02, 0.05$.

We certainly agree with \citet{ArgotiGarcia2018}, who claim that the in-control ARL is often below 370.4, and thus the chart triggers {\it more false alarms than expected}.
\vskip2mm

\citet{Morais2016}
also provides a brief account of some variants of the $np$-chart with 3-sigma control limits to remedy these issues regarding its in-control and out-of-control ARL performance.
These variants are thoroughly discussed by
\citet[pp.\ 182--186]{Ryan1989}
and
\citet{RyanSchwertman1997}
and
can be roughly divided into two categories, 
according to the adopted approach:
1) transforming data;
2) modifying control limits.

For a detailed discussion on these alternative approaches, the reader is referred to 
\citet[pp.\ 187--197]{Ryan2011}.
For instance, Table 6.4 of
\citet[p.\ 192]{Ryan2011}
provides a comparison of the traditional $np$-chart with 3-sigma control limits and the chart based on the arcsin transformation approach
---
in this case, the control statistic is $Y_t = \arcsin (\sqrt{X_t/n})$
---,
when it comes to the minimum sample size necessary to enable the LCL to be a positive integer.

Regretfully, this and the other variants of the $np$-chart with 3-$\sigma$ limits discussed by
\citet[pp.\ 182--186]{Ryan1989},
\citet{RyanSchwertman1997},
\citet[pp.\ 187--197]{Ryan2011},
or proposed by
\citet{Acosta1999}
to mitigate the poor performance of that traditional chart are all ARL-biased, in the sense that some off-target ARL values exceed the on-target ARL, as reported by
\citet{Morais2016}.


\section{Re-examining the ARL-unbiased np-chart for independent binomial counts}

The term \textit{ARL-unbiased} is attributable to
\cite{PignatielloAcostaRao1995},
who used it to coin any quality control chart for which all out-of-control ARL values are smaller than the in-control ARL.

The ARL-unbiased $np$-chart defined by
\citet{Morais2016}
was derived by exploring the notion of uniformly most powerful unbiased (UMPU) tests with randomization probabilities
(see \citealp[p.\ 126]{Lehmann1959})
to eliminate the bias of the ARL function of the $np$-chart for independent binomial counts.
This chart triggers a signal at sample $t$ with:
\begin{itemize}
\item
probability one if the observed number of nonconforming items in sample $t$, $x_t$, is beyond the lower and upper control limits, $L$ and $U$;
\item
probability $\gamma_U$ (resp.\ $\gamma_L$) if $x_t=U$ (resp.\ $x_t=L$).
\end{itemize}
As a result, the ARL-unbiased $np$-chart emits a signal with a probability
\begin{equation}
\xi_{unb}(p) =  1-\sum_{x=L}^{U}P_{n,p}(x) + \gamma_L \times P_{n,p}(L) + \gamma_{U} \times P_{n,p}(U)
\end{equation} 
and its ARL function is evidently equal to
\begin{equation}
ARL_{unb}(p) =  1/\xi_{unb}(p).
\end{equation} 

The corresponding ARL function attains a maximum equal to a pre-stipulated value $ARL_0 = 1/\alpha$, where $\alpha$ represents the probability of triggering a false alarm.

As shown by
\citet[Appendix A]{Morais2016},
the randomization probabilities are obtained by solving a system of two linear equations and are given by
\begin{equation}
\label{eq-gammaLandgammaU}
\gamma_{L} = \frac{de-bf}{ad-bc}
\quad
\text{and}
\quad
\gamma_{U}
= \frac{af-ce}{ad-bc},
\end{equation}
where
$~a= P_{n,p_0}(L)$,
$~b= P_{n,p_0}(U)$,
$~c=L \times P_{n,p_0}(L)$,
$~d=U \times P_{n,p_0}(U)$,
$e= \alpha - 1 + \sum_{x=L}^{U} P_{n,p_0}(x)$,
$~f= \alpha \times np_0 - np_0 + \sum_{x=L}^{U} x \times P_{n,p_0}(x)$.

\citet[Appendix A]{Morais2016}
also proposes a linear search of $(L,U)$ in a specific grid of points until the solution $(\gamma_L,\gamma_U)$ given by
(\ref{eq-gammaLandgammaU})
belongs to the unit square $(0,1)^2$.

It is worth mentioning that \citet{PaulinoMoraisKnoth2016} defined an alternative search algorithm to obtain the control limits of the ARL-unbiased $c$-chart for independent Poisson counts. This algorithm can be adapted straightforwardly to obtain the control limits of the ARL-unbiased $np$-chart.

Unbeknownst to \citet{Morais2016}, a third possible search algorithm has already been proposed by \cite{GeyerMeeden2005} to define the critical region of the UMPU test for the probability of success of a binomial distribution. Furthermore, we can take advantage of the {\it ump} package \citep{GeyerMeeden2004} in R \citep{R2013} to obtain $L$ and $U$ and the corresponding randomization probabilities. \citet[p.\ 3]{GeyerMeeden2004} and the {\it vignette} associated with the {\it ump} R package,
\citet{GeyerMeeden2017}, describe the search procedure yielding these two control limits thoroughly.


\subsection{Illustrations in R}

{\bf Example 1.}
We resorted to the {\it ump} R package to obtain the control limits and randomization probabilities of several ARL-unbiased $np$-charts when $\alpha = 0.0027 \simeq 1/370.4$.
Table \ref{tab-ControlLimitsRandomizationProbabilitiesTable6dot4Ryan2011page192}
contains the results for the target values $p_0$ in
\citet[p.\ 192, Table 6.4]{Ryan2011}, 
for which the associated minimum sample size $n_{min}$, necessary to enable LCL to be a positive integer for the arcsin method, does not exceed $1000$.

We confirmed that this R package yields the same results as the search algorithm described by
\citet{Morais2016}
and the adaptation of the one proposed by
\citet{PaulinoMoraisKnoth2016}.

\begin{table}[!ht]
\caption{Control limits and randomization probabilities of the ARL-unbiased $np$-charts
---
$\alpha = 0.0027$.}
\label{tab-ControlLimitsRandomizationProbabilitiesTable6dot4Ryan2011page192}
\setlength\tabcolsep{5pt}
\centering
\begin{small}
\begin{tabular}[h]{l r c c }
\toprule
$p_0$ &
$n$ & 
$[LCL, UCL]$ &
$(\gamma_L, \gamma_U)$ \\
\midrule
$ 0.1 $ & $ 22 $ & $[ 0 , 8 ]$ & $( 0.020094 , 0.784673 )$ \\ 
$ 0.08 $ & $ 28 $ & $[ 0 , 8 ]$ & $( 0.020421 , 0.503841 )$ \\ 
$ 0.06 $ & $ 37 $ & $[ 0 , 8 ]$ & $( 0.019651 , 0.408450 )$ \\ 
$ 0.05 $ & $ 45 $ & $[ 0 , 8 ]$ & $( 0.020029 , 0.295786 )$ \\ 
$ 0.04 $ & $ 56 $ & $[ 0 , 8 ]$ & $( 0.019666 , 0.259297 )$ \\ 
$ 0.03 $ & $ 75 $ & $[ 0 , 8 ]$ & $( 0.019687 , 0.195898 )$ \\ 
$ 0.02 $ & $ 112 $ & $[ 0 , 8 ]$ & $( 0.019344 , 0.164652 )$ \\ 
$ 0.01 $ & $ 225 $ & $[ 0 , 8 ]$ & $( 0.019382 , 0.109819 )$ \\ 
$ 0.005 $ & $ 450 $ & $[ 0 , 8 ]$ & $( 0.019311 , 0.090057 )$ \\ 
\bottomrule
\end{tabular}
\end{small}
\end{table}

The interested quality practitioner should note that running the command involving the function {\it umpu.binom } from the R package {\it ump} 
\begin{small}
\begin{verbatim}
print(umpu.binom(seq(0,22),22,0.1,0.0027))
\end{verbatim}
\end{small}
produces a vector with the values of the critical function of the UMPU test for
$x \in \{0, 1, \dots, 22\}$, in particular the following output 
\begin{footnotesize}
\begin{verbatim}
 [1] 0.02009428 0.00000000 0.00000000 0.00000000 0.00000000 0.00000000
 [7] 0.00000000 0.00000000 0.78467314 1.00000000 1.00000000 1.00000000
[13] 1.00000000 1.00000000 1.00000000 1.00000000 1.00000000 1.00000000
[19] 1.00000000 1.00000000 1.00000000 1.00000000 1.00000000
\end{verbatim}
\end{footnotesize}
Since the $1st$ and $9th$ entries are different from $0$ or $1$, this output should read as follows:
$L=1-1=0$;
$\gamma_L=0.02009428$;
$U=9-1=8$;
$\gamma_U=0.78467314$.

Curiously enough, the control limits coincide for all the pairs $(p_0,n)$.
We firmly believe this is because the expected number of nonconforming items for all the sample sizes considered in Table \ref{tab-ControlLimitsRandomizationProbabilitiesTable6dot4Ryan2011page192}
is invariably around 2.2.
The randomization probabilities associated with the control limits $L=0$ and $U=8$ certainly differ.

Even though $L=0$, we are not dealing with an upper one-sided $np$-chart due to the randomization of our decision to trigger a signal whenever the observed number of nonconforming items equals $L=0$.
\vskip4mm

\noindent
{\bf Example 2.}
Now, we provide the ARL profiles of two $np$-charts, for $\alpha = 0.0027$ and $(n,p_0) = (200, 0.05), (400, 0.03)$.
The first one is based on an {\it arcsin transformation}, namely
$Y_t = \arcsin ( \sqrt{(X_t + 3/8)/(n + 3/4)} )$, as described by
\citet[p.\ 188]{Ryan2011}.
The control limits written for $Y_t$ are given by $\arcsin(\sqrt{p_0}) \pm 3/(2 \sqrt{n})$.
The ones for $X_t$ can be taken from
\citet[p.\ 191, Table 6.3]{Ryan2011}:
\begin{itemize}
\item
$[LCL, UCL]=[2,20]$, for $(n,p_0) = (200, 0.05)$;
\item
$[LCL, UCL]=[4,23]$, for $(n,p_0) = (400, 0.03)$.
\end{itemize}
The second one is the ARL-unbiased $np$-chart.
Its control limits and randomization probabilities are equal to:
\begin{itemize}
\item
$[L,U] = [2,21]$ and $(\gamma_L,\gamma_U) = (0.609250, 0.939349)$, for $(n,p_0) = (200, 0.05)$;
\item
$[L,U] = [3,24]$ and $(\gamma_L,\gamma_U) = (0.689676, 0.867489)$, for $(n,p_0) = (400, 0.03)$.
\end{itemize}

\begin{figure}[!ht]
\centering
\includegraphics[scale=.68]{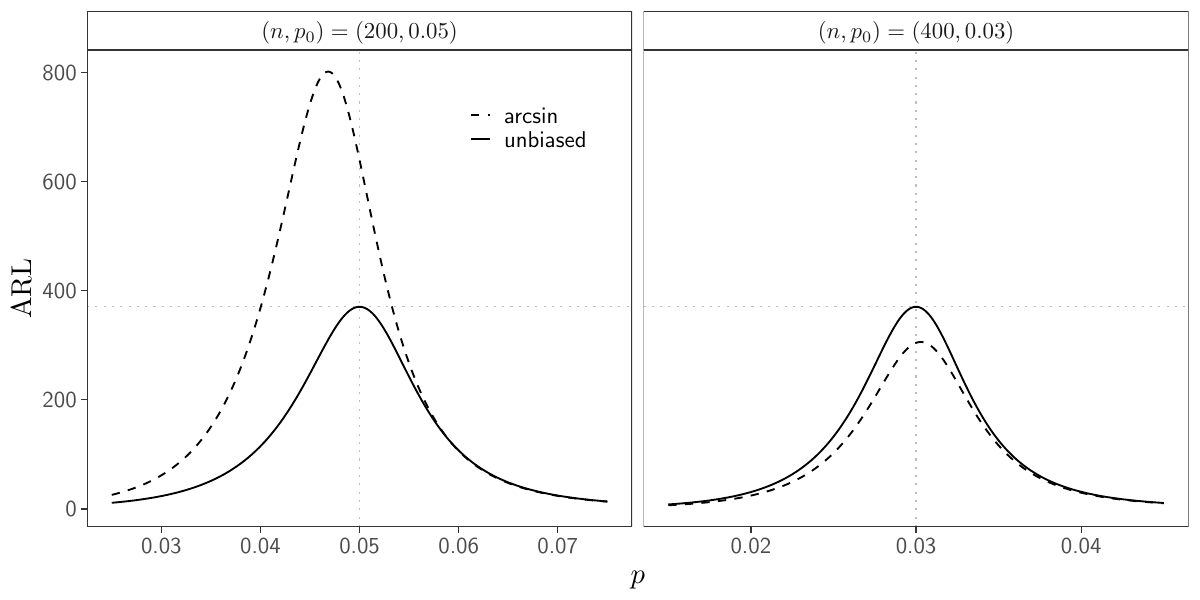}
\caption{ARL profiles of the ARL-unbiased $np$-chart and the $np$-chart based on the arcsin transformation --- $\alpha = 0.0027$.}
\label{fig-ARLunbiasedNPchartandNPchartbasedonArcsinTransformation}
\end{figure}

We are dealing with charts that are not matched in-control.
On the one hand, the ARL-unbiased $np$-chart has an on-target ARL equal to
$ARL_{unb}(p_0) = 1/\alpha \simeq 370.4$.
On the other hand, the $np$-chart based on the arcsin transformation has an in-control ARL very distinct from $1/\alpha$:
$ARL(p_0) = 304.307$ and $639.412$, for $(n,p_0) = (200, 0.05)$ and $(400, 0.03)$, respectively.

Here are a few off-target ARL values, in particular in the presence of a decrease or an increase of $10\%$:
\begin{itemize}
\item
$(n,p_0) = (200, 0.05)$

$ARL(0.9 \times p_0) = 742.266$, $ARL(1.1 \times p_0) = 266.920$ (arcsin transformation)

$ARL_{unb}(0.9 \times p_0) = 248.026$, $ARL_{unb}(1.1 \times p_0) = 242.188$;
\item
$(n,p_0) = (400, 0.03)$

$ARL(0.9 \times p_0) = 179.852$, $ARL(1.1 \times p_0) = 204.969$ (arcsin transformation)

$ARL_{unb}(0.9 \times p_0) = 232.397$, $ARL_{unb}(1.1 \times p_0) = 226.693$.
\end{itemize}

Judging by the ARL values for $(n,p_0) = (200, 0.05)$ and the corresponding ARL profiles in
Figure \ref{fig-ARLunbiasedNPchartandNPchartbasedonArcsinTransformation},
we can claim that the $np$-chart based on the arcsin transformation is expected to detect later any decreases and small increases in the fraction nonconforming than the ARL-unbiased $np$-chart.
This is essentially due to the biased character of the ARL profile of the former chart and the fact that in-control ARL substantially exceeds the pre-specified value $1/\alpha$.

When $(n,p_0) = (400, 0.03)$, the $np$-chart based on the arcsin transformation is {\it nearly} ARL-unbiased (because of the large sample size) and outperforms the ARL-unbiased $np$-chart (due to a smaller in-control ARL value it).
\vskip4mm

We wrap up this section, proposing a graphic display for the ARL-unbiased $np$-chart.
It is inspired by \citet[Example 3]{PaulinoMoraisKnoth2019}. However, we take advantage of the {\it qcc} package for the R statistical environment
\citep{Scrucca2004},
which allows the quality practitioner to plot, for example, Shewhart quality control charts for continuous, attribute and count data.

In order to visualize the ARL-unbiased $np$ plot with the {\it qcc} package, we had to modify the code to calculate the control limits and the corresponding randomization probabilities and to include the randomization of the emission of the signal.
This latter feature is accomplished by simply generating a pseudorandom number from a Bernoulli distribution, with parameter $\gamma_L$ (resp.\ $\gamma_U$) every time the control statistic of the ARL-unbiased $np$-chart is equal to $L$ (resp.\ $U$).

To distinguish the observations beyond the control limits from the out-of-control observations due to the randomization of the signal the former are marked in red and the latter in orange.
The observation is marked in black if the randomization did not lead to an out-of-control signal.
\vskip2mm

\begin{figure}[!ht]
\centering
\includegraphics[scale=.78]{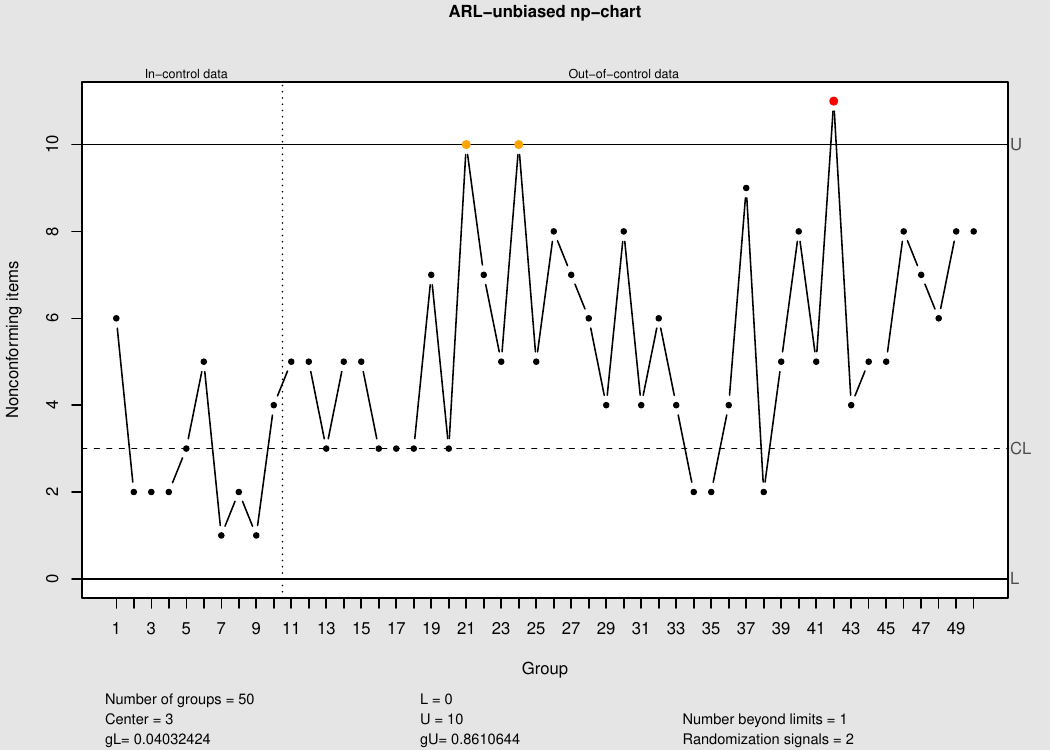}
\caption{ARL-unbiased $np$-chart
---
$n=100$,
$p_0 = 0.03$ (first 10 samples),
$p_1 = 0.05$ (remaining samples), and
$\alpha = 0.0027$.}
\label{fig-ARLunbiasedNPchartAdaptedQCCplot}
\end{figure}

\noindent
{\bf Example 3.}
Since detecting upward and downward shifts in the fraction of nonconforming is crucial to identify process deterioration and improvement (respectively), an ARL-unbiased $np$ chart can be used to monitor shifts in $p$.

Let us consider:
$n=100$;
$p_0 = 0.03$;
and $\alpha = 1/0.0027$.
In this case, the control limits and the associated randomization probabilities of the ARL-unbiased $np$-chart are given by $[L, U]=[0, 10]$ and $(\gamma_L, \gamma_U) = (0.040324, 0.861064)$.

Figure \ref{fig-ARLunbiasedNPchartAdaptedQCCplot}
refers to the ARL-unbiased $np$-chart along with numbers of nonconforming items in fifty simulated samples of size $n=100$ each
---
the first ten observations refer to the in-control process $(p = p_0 = 0.03)$, the last forty are associated with a sustained shift in $p$ from $p_0 = 0.03$ to $p_1 = 0.05$.
This adapted {\it qcc} plot also comprises the control limits $([L, U]=[0, 10])$ and the target value of mean number of nonconforming items per sample $(CL = np_0=3)$.

Observations 21 and 24 account for signals because they coincide with the upper control limit, and the corresponding generated pseudorandom numbers from the Bernoulli distribution with parameter $\gamma_U$ are equal to 1;
they are highlighted in orange in
Figure \ref{fig-ARLunbiasedNPchartAdaptedQCCplot}.

Moreover, observation 42 is also responsible for a signal because it is beyond the control limits, hence marked in red.

Furthermore, since
$ARL_{unb}(0.05) = 38.307$, we can somehow affirm that the first of those three valid signals occurred 27 observations earlier than expected.


\subsection{Comparing the performance of three search algorithms}

We get the same results regardless of the search algorithm used to obtain the ARL-unbiased design. Consequently, comparing the computation times of the three search algorithms seems pertinent.

Table \ref{table-ComparisonExecutionTimes} comprises median computation times for the wide constellation of values of $(n,p_0)$ taken from \citet[p.\ 191, Table 6.3]{Ryan2011}.

These computation times refer to a computer with an Intel(R) Core(TM) i7-8565U CPU @ 1.80GHz, and to 1000 runs of each algorithm for each pair $(n,p_0)$.

\begin{table}
\caption{Benchmarking median computation times of the search algorithms by
\citet[GM]{GeyerMeeden2004},
\citet[M]{Morais2016},
and
\citet[PMK]{PaulinoMoraisKnoth2016}.}
\label{table-ComparisonExecutionTimes}
\setlength\tabcolsep{5pt}
\centering
\begin{footnotesize}
\begin{tabular}[h]{r c c c c c c }
\toprule
  $n$& $p_0$& $[L,U]$& $(\gamma_L,\gamma_U)$& GM& M& PMK \\ 
  \midrule
  100 & 0.120 & [4,23] & (0.019302,0.613287) & 0.003010 & 0.000748 & 0.001687 \\ 
   & 0.100 & [2,20]    & (0.758227,0.290342) & 0.001911 & 0.000817 & 0.001719 \\ 
   & 0.090 & [2,19]    & (0.182436,0.668777) & 0.001911 & 0.000749 & 0.001571 \\ 
  \midrule
  200 & 0.100 & [9,34] & (0.047491,0.565995) & 0.003485 & 0.000750 & 0.002224 \\ 
   & 0.080 & [6,29]    & (0.259115,0.728392) & 0.003522 & 0.000767 & 0.001941 \\ 
   & 0.060 & [3,23]    & (0.796362,0.121007) & 0.003397 & 0.000808 & 0.001709 \\ 
   & 0.050 & [2,21]    & (0.609250,0.939349) & 0.003512 & 0.000810 & 0.001826 \\ 
  \midrule
  300 & 0.100 & [16,47]& (0.143789,0.716898) & 0.005026 & 0.000812 & 0.015066 \\ 
   & 0.080 & [11,39]   & (0.673665,0.155575) & 0.005110 & 0.000788 & 0.001818 \\ 
   & 0.060 & [7,32]    & (0.469865,0.855579) & 0.005567 & 0.000813 & 0.001864 \\ 
   & 0.050 & [5,28]    & (0.514766,0.834400) & 0.005098 & 0.000828 & 0.001950 \\ 
   & 0.040 & [3,24]    & (0.725030,0.984107) & 0.005185 & 0.000804 & 0.001776 \\ 
   & 0.030 & [2,19]    & (0.107248,0.199993) & 0.005090 & 0.000716 & 0.001604 \\
  \midrule
  400 & 0.100 & [23,59]& (0.712528,0.299008) & 0.006673 & 0.000806 & 0.003489 \\ 
   & 0.050 & [8,34]    & (0.807676,0.094564) & 0.006562 & 0.000801 & 0.001704 \\ 
   & 0.030 & [3,24]    & (0.689676,0.867489) & 0.006629 & 0.000805 & 0.001781 \\
  \midrule
  600 & 0.100 & [39,83]& (0.659242,0.257328) & 0.009782 & 0.000842 & 0.046525 \\ 
   & 0.050 & [15,47]   & (0.871771,0.145461) & 0.009741 & 0.000804 & 0.001712 \\ 
   & 0.030 & [7,32]    & (0.359558,0.522741) & 0.009809 & 0.000803 & 0.001754 \\ 
   & 0.020 & [3,24]    & (0.655988,0.758776) & 0.009803 & 0.000803 & 0.001984 \\ 
  \midrule
  800 & 0.100 & [56,107] & (0.251973,0.860408) & 0.012903 & 0.000793 & 0.002537 \\ 
   & 0.050 & [23,60]     & (0.350596,0.646785) & 0.012962 & 0.000799 & 0.001902 \\ 
   & 0.030 & [11,40]     & (0.419887,0.592496) & 0.012957 & 0.000771 & 0.001855 \\ 
   & 0.020 & [6,29]      & (0.103467,0.173355) & 0.012956 & 0.000737 & 0.001658 \\ 
  \midrule
  1000 & 0.100 & [73,130]& (0.246911,0.85369) & 0.016033 & 0.000834 & 0.107703 \\ 
   & 0.050 & [31,72]     & (0.185000,0.461136) & 0.016160 & 0.000779 & 0.001989 \\ 
   & 0.030 & [15,48]     & (0.736601,0.930043) & 0.016085 & 0.000795 & 0.001780 \\ 
   & 0.020 & [8,35]      & (0.656995,0.772611) & 0.016168 & 0.000799 & 0.001750 \\ 
   & 0.010 & [2,21]      & (0.506441,0.538284) & 0.015978 & 0.000796 & 0.018576 \\ 
  \midrule
  2000 & 0.100 & [161,241] & (0.450027,0.066440) & 0.031263 &  0.000857 & 0.005863 \\ 
   & 0.050 & [72,131]      & (0.606773,0.925808) & 0.031448 & 0.000835 & 0.002599 \\ 
   & 0.030 & [39,84]       & (0.053625,0.204393) & 0.031411 & 0.000780 & 0.002242 \\ 
   & 0.020 & [23,60]       & (0.168336,0.266647) & 0.031381 & 0.000751 & 0.002331 \\ 
   & 0.010 & [8,35]        & (0.610506,0.657812) & 0.031365 & 0.000797 & 0.001805 \\ 
   & 0.007 & [4,27]        & (0.839024,0.838988) & 0.031400 &  0.000799 & 0.001763 \\ 
   \bottomrule
\end{tabular}
\end{footnotesize}
\end{table}

\begin{figure}[!ht]
\centering
\includegraphics[scale=.75]{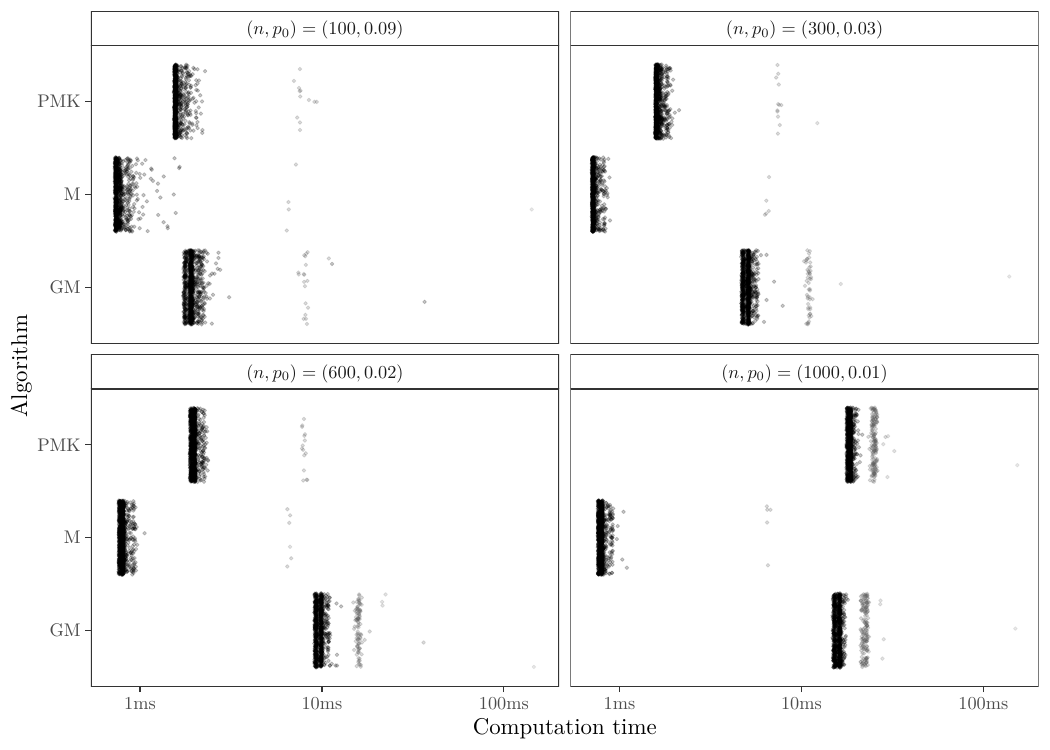}
\caption{Jitter plots of the computation times of the search algorithms by
\citet[GM]{GeyerMeeden2004},
\citet[M]{Morais2016},
and
\citet[PMK]{PaulinoMoraisKnoth2016}.}
\label{fig-ARLunbiasedNPchartbenchmarks}
\end{figure}

It is apparent from the jitter plots in Figure \ref{fig-ARLunbiasedNPchartbenchmarks}
that the benchmarking computation times of the three algorithms rarely exceed 100ms, even for large $n$.

Moreover, judging by Figure \ref{fig-ARLunbiasedNPchartbenchmarks} and the values given in Table \ref{table-ComparisonExecutionTimes}, the search algorithm proposed by \citet[M]{Morais2016} appears to be the fastest as far as the benchmarking (medians) computation times are concerned:
most of the associated computation times do not even exceed 1ms.

As we take larger values of $n$ and smaller values of $p_0$, Table \ref{table-ComparisonExecutionTimes} and Figure \ref{fig-ARLunbiasedNPchartbenchmarks} suggest that: the algorithms proposed by \citet[GM]{GeyerMeeden2004} and \citet[PMK]{PaulinoMoraisKnoth2016}  increase their (median) computation times considerably;
however, there are rarely any changes in most computation times of algorithm M.

This last finding is due to the convenient initial pair of control limits and the suitably narrow grid of potential control limits that quickly lead to the admissible randomization probabilities.

By restricting the search of the control limits to a grid that only leads to admissible randomization probabilities, algorithm PMK is in most cases faster than algorithm GM.
\vskip4mm

Paraphrasing \citet{Pascual2010},
the ARL-unbiased $np$-chart we revisited {\it ``balances'' control limits so that small increases in} the fraction nonconforming $p$ {\it are detected about as well as small decreases} in $p$.

Please note that simple R scripts were written to produce all the results and graphs and will be made available to those interested and request them from the second author.


\section*{Acknowledgements}

The first author acknowledges the financial support of the Portuguese FCT -- Funda\-\c{c}\~ao para a Ci\^encia e a Tecnologia, through the projects UIDB/04621/2020 and UIDP/04621/2020 of CEMAT/IST-ID (Center for Computational and Stochastic Mathematics), Instituto Superior T\'ecnico, Universidade de Lisboa.

We are greatly indebted to the referee(s) who selflessly devoted his/her(their) time to review our work.


\bibliographystyle{abbrvnat}

\begin{thebibliography}{17}
\providecommand{\natexlab}[1]{#1}
\providecommand{\url}[1]{\texttt{#1}}
\expandafter\ifx\csname urlstyle\endcsname\relax
  \providecommand{\doi}[1]{doi: #1}\else
  \providecommand{\doi}{doi: \begingroup \urlstyle{rm}\Url}\fi

\bibitem[Acosta-Mej\'{\i}a(1999)]{Acosta1999}
C.~A. Acosta-Mej\'{\i}a.
\newblock Improved p-charts to monitor process quality.
\newblock \emph{IIE Transactions}, 31:\penalty0 509--516, 1999.
\newblock \doi{10.1080/07408179908969854}.

\bibitem[Argoti and Garc\'{\i}a(2018)]{ArgotiGarcia2018}
M.~A. Argoti and A.~C. Garc\'{\i}a.
\newblock A novel approach for estimating the {ARL}-bias severity of {S}hewhart
  p-charts.
\newblock \emph{International Journal for Quality Research}, 12:\penalty0
  209--226, 2018.
\newblock \doi{10.18421/IJQR12.01-12}.

\bibitem[Cruz(2019)]{Cruz2019}
C.~J. Cruz.
\newblock Cartas com {ARL} sem vi\'es para processos i.i.d.\ e {AR(1)} com
  marginais binomiais ({O}n {ARL}-unbiased charts for i.i.d.\ and {AR(1)}
  binomial counts).
\newblock Master's thesis, Department of Mathematics, Instituto Superior
  T\'ecnico, Universidade de Lisboa, 2019.
\newblock URL
  \url{https://fenix.tecnico.ulisboa.pt/cursos/mma/dissertacao/1128253548921853}.

\bibitem[Geyer and Meeden(2004)]{GeyerMeeden2004}
C.~J. Geyer and G.~D. Meeden.
\newblock ump: An {R} package for {UMP} and {UMPU} tests, 2004.
\newblock URL \url{https://CRAN.R-project.org/package=ump}.

\bibitem[Geyer and Meeden(2005)]{GeyerMeeden2005}
C.~J. Geyer and G.~D. Meeden.
\newblock Fuzzy and randomized confidence intervals and p-values.
\newblock \emph{Statistical Science}, 20:\penalty0 358--366, 2005.
\newblock \doi{10.1214/088342305000000340}.

\bibitem[Geyer and Meeden(2017)]{GeyerMeeden2017}
C.~J. Geyer and G.~D. Meeden.
\newblock Design of the ump package, 2017.
\newblock URL
  \url{https://cran.r-project.org/web/packages/ump/vignettes/design.pdf}.

\bibitem[Lehmann(1959)]{Lehmann1959}
E.~L. Lehmann.
\newblock \emph{Testing Statistical Hypotheses}.
\newblock John Wiley \& Sons, New York, 1959.

\bibitem[Morais(2016)]{Morais2016}
M.~C. Morais.
\newblock An {ARL}-unbiased np-chart.
\newblock \emph{Economic Quality Control}, 31:\penalty0 11--21, 2016.
\newblock \doi{10.1515/eqc-2015-0013}.

\bibitem[Pascual(2010)]{Pascual2010}
F.~Pascual.
\newblock {EWMA} charts for the {W}eibull shape parameter.
\newblock \emph{Journal of Quality Technology}, 42:\penalty0 400--416, 2010.
\newblock \doi{10.1080/00224065.2010.11917836}.

\bibitem[Paulino et~al.(2016)Paulino, Morais, and
  Knoth]{PaulinoMoraisKnoth2016}
S.~Paulino, M.~C. Morais, and S.~Knoth.
\newblock An {ARL}-unbiased c-chart.
\newblock \emph{Quality and Reliability Engineering International},
  32:\penalty0 2847--2858, 2016.
\newblock \doi{10.1002/qre.1969}.

\bibitem[Paulino et~al.(2019)Paulino, Morais, and
  Knoth]{PaulinoMoraisKnoth2019}
S.~Paulino, M.~C. Morais, and S.~Knoth.
\newblock On {ARL}-unbiased c-charts for {INAR(1) P}oisson counts.
\newblock \emph{Statistical Papers}, 60:\penalty0 1021--1038, 2019.
\newblock \doi{10.1007/s00362-016-0861-9}.

\bibitem[Pignatiello et~al.(1995)Pignatiello, Acosta, and
  Rao]{PignatielloAcostaRao1995}
J.~J. Pignatiello, Jr., C.~A. Acosta, and B.~V. Rao.
\newblock The performance of control charts for monitoring process dispersion.
\newblock In \emph{4th Industrial Engineering Research Conference Proceedings,
  Nashville, Tennessee, USA}, pages 320--328, 1995.

\bibitem[{R Core Team}(2022)]{R2013}
{R Core Team}.
\newblock \emph{R: A Language and Environment for Statistical Computing}.
\newblock R Foundation for Statistical Computing, Vienna, Austria, 2022.
\newblock URL \url{https://www.R-project.org/}.

\bibitem[Ryan(1989)]{Ryan1989}
T.~P. Ryan.
\newblock \emph{Statistical Methods for Quality Improvement}.
\newblock John Wiley \& Sons, New York, 1989.

\bibitem[Ryan(2011)]{Ryan2011}
T.~P. Ryan.
\newblock \emph{Statistical Methods for Quality Improvement, Third Edition}.
\newblock John Wiley \& Sons, 2011.
\newblock \doi{10.1002/9781118058114}.

\bibitem[Ryan and Schwertman(1997)]{RyanSchwertman1997}
T.~P. Ryan and N.~C. Schwertman.
\newblock Optimal limits for attributes control charts.
\newblock \emph{Journal of Quality Technology}, 29:\penalty0 86--98, 1997.
\newblock \doi{10.1080/00224065.1997.11979728}.

\bibitem[Scrucca(2004)]{Scrucca2004}
L.~Scrucca.
\newblock qcc: an {R} package for quality control charting and statistical
  process control.
\newblock \emph{R News}, 4:\penalty0 11--17, 2004.

\end{thebibliography}

\end{document}